\documentclass{nature2}

\usepackage[numbers,super,sort&compress]{natbib}
\usepackage{graphicx}
\usepackage{amsmath,amssymb}
\usepackage{url}
\graphicspath{{./}{Figures/}{1st_submission/Figures/}}

\title{Marine cloud brightening can reorganize the global teleconnection network}

\author{
E.~Vos$^{1}$,
T.~Goren$^{1}$
\\
\small
$^{1}$Department of Environment, Planning and Sustainability, Bar‐Ilan University, Ramat Gan, Israel\\
}

\begin{document}

\maketitle
Corresponding author: Eran Vos
\newline
Email: Eran.vos@gmail.com

\begin{abstract}
Marine Cloud Brightening (MCB) has been proposed as a solar radiation modification strategy to offset global warming by increasing the reflectivity of low-level marine clouds. Previous studies have focused mainly on effects on mean temperature and precipitation, with less attention to impacts on climate variability modes and their teleconnections. Here, we examine how MCB influences major modes of variability, such as El Niño, and their teleconnection patterns using simulations from the Community Earth System Model v2. We show that MCB alters the amplitude, timescales, and spatial connectivity of these modes depending on perturbation level and deployment region. Subtle perturbations can shift anthropogenically altered teleconnections toward their pre-industrial configuration, whereas stronger perturbations can produce configurations that differ from both the pre-industrial and baseline states. These changes represent unintended dynamical consequences of MCB that are not captured by global mean temperature alone.

\end{abstract}

\section*{Introduction}
Solar Radiation Modification (SRM) has been proposed as a potential complement to emissions reductions to mitigate climate risks by increasing planetary albedo and partially offsetting greenhouse gas-driven warming \citep{IPCC2021}. Marine Cloud Brightening (MCB) is one such strategy, aiming to enhance the reflectivity of low-level marine liquid clouds by increasing aerosol concentrations within the marine boundary layer. Elevated aerosol concentrations increase cloud droplet number, reduce droplet size, and thereby enhance cloud albedo, with additional effects on cloud lifetime \citep{Twomey1977,Albrecht1989,diamond2022assess,Feingold2024,goren2022projecting,latham2014marine}. These changes alter the Earth’s radiative balance and can potentially reduce the global mean temperature \citep{Rasch2024GMD_MCBprotocol,Lee2025GL113728,Chen2024GL108860,Chen2025JD041245,Zhao2021,Latham2012,Stjern2018,Bala2011,Haruki2026,Latham2008,Rasch2009}.

Teleconnections link climate anomalies across distant regions through large-scale atmospheric and oceanic circulation. Through these connections, anomalies in one region can influence weather and climate in other regions. Recent studies show that the structure of global teleconnections has already shifted relative to the pre-industrial climate as a result of anthropogenic forcing \citep{McGregor2014,Vos2025}, for example, through documented changes in El Niño–Southern Oscillation (ENSO) teleconnections that influence the North Pacific and North American climate \citep{McGregor2014}. MCB-induced perturbations may generate new anomalies and disrupt the natural covariability among climate modes \citep{Xing2025}, thereby modifying existing teleconnections or generating new ones and potentially affecting remote climate and weather patterns. Recent modeling experiments further demonstrate that targeted MCB in the southeast Pacific can weaken El-Niño events and their associated teleconnections, with the response depending on the timing and duration of the intervention \citep{Wan2026}. A coordinated model intercomparison shows that sustained MCB over the Southeast Pacific produces a robust La Niña-like SST response across the Community Earth System Model version 2 (CESM2), the Energy Exascale Earth System Model version 2 (E3SMv2), and the United Kingdom Earth System Model version 1 (UKESM1), although its magnitude varies substantially among models \citep{Rasch2024GMD_MCBprotocol}. Complementary CESM2 experiments indicate that this response is accompanied by changes in the Walker circulation and associated hydroclimate across the tropics and subtropics \citep{Chen2024GL108860,Chen2025JD041245,Xing2025}.
Regional MCB deployments in midlatitude basins were also shown to produce responses that propagate to distant regions \citep{Haruki2026,wan2024diminished}. These studies demonstrate that MCB does not necessarily impose uniform cooling but can reorganize large-scale atmospheric circulation, even when the forcing is adjusted to stabilize global mean temperature \citep{Lee2025GL113728}. This circulation reorganization may be manifested through changes in major modes of climate variability, including the ENSO, North Atlantic Oscillation (NAO), Southern Annular Mode (SAM), Pacific Decadal Oscillation (PDO), and Indian Ocean Dipole (IOD) \citep{Trenberth1997,Wallace1995,Thompson2000,lieber2024historical,Yuan2020,Zwiers2017,Williams2011}, and influence the coherence of droughts, floods, and heatwaves far beyond the deployment region \citep{yeh2018enso,Mukherjee2021,Abiy2019,Dilley1995}. 
 
Here, we explore how different MCB deployment strategies and perturbation levels reorganize the global teleconnection network, either shifting it toward its pre-industrial structure or pushing it farther away from that state relative to the baseline climate. We analyze CESM2 MCB simulations \citep{Chen2025JD041245,Rasch2024GMD_MCBprotocol,Chen2024GL108860,Henry2025EF006508,Haruki2026}, conducted under the SSP2–4.5 scenario \citep{ONeill2017} for the period 2035–2069. These simulations currently provide the only set of MCB perturbation experiments that systematically explore multiple deployment regions and perturbation levels within a consistent modeling configuration. While different implementations of MCB (e.g., explicit sea-salt aerosol injection, in which emitted particles are transported, activated, and removed by the model, versus prescribed cloud droplet number concentration perturbations, which directly modify cloud droplet concentrations without explicitly simulating the intervening aerosol processes) can produce differences in regional cloud responses \citep{Chen2025JD041245,Haruki2026}, previous studies indicate that their large-scale climate and circulation responses are broadly consistent when the imposed forcing is comparable \citep{Rasch2024GMD_MCBprotocol,Rasch2009}, supporting the use of this framework to investigate teleconnection dynamics. The SSP2–4.5 pathway represents a moderate forcing scenario, providing a reference climate in which the teleconnection response to MCB can be more clearly identified. Such an experimental design enables a systematic assessment of how the location and magnitude of MCB perturbations influence large-scale climate variability. The experimental design spans multiple perturbation levels and deployment regions, alongside a baseline (SSP2-4.5) simulation without MCB. A pre-industrial control simulation serves as the reference state for internal climate variability. Because the baseline and the MCB simulations share the same SSP2–4.5 forcing pathway, differences between them primarily reflect the imposed MCB perturbations rather than the underlying greenhouse-gas–driven warming.

\section*{Results}

In this work, we analyze two complementary datasets that use different implementations of MCB: an idealized prescribed-Cloud Droplet Number Concentration (CDNC) approach and a regional sea-salt aerosol emission approach. The first dataset consists of CESM2 simulations that follow the susceptibility-based MCB framework \citep{Chen2025JD041245}, hereafter referred to as the "most-susceptibile MCB" MCB approach. In these experiments, CDNC is prescribed to 375 cm$^{-3}$ over a fraction of ocean grid cells ranked by their sensitivity of the shortwave cloud radiative effect to an increase in CDNC. The analyzed perturbation levels correspond to 2.5\%, 5\%, 7.5\%, and 12.5\% of ocean grid cells experiencing an increase in CDNC (Figure~1). These experiments are conducted alongside a baseline scenario without MCB and a preindustrial control simulation (for more details, see Methods and Table~SI~1). The second dataset comprises regional sea-salt aerosol perturbation experiments, hereafter referred to as "regional MCB" \citep{Haruki2026}, in which MCB is implemented by increasing sea-salt aerosol emissions over specific marine regions (Figure~2) in the Indian, Pacific, Atlantic, and Southern Oceans (Table~SI~1). In these simulations, the perturbation is applied to aerosol (sea-salt) emissions rather than prescribing CDNC directly, and the resulting radiative forcing varies across regions \citep{Haruki2026}. The baseline consists of a 16-member ensemble, the MCB 5\% simulation consists of a 10-member ensemble, and all other simulations have a single ensemble member. Together, these datasets allow systematic comparison across different MCB perturbation levels and deployment locations. 
Each deployment produces a different reduction in GMST. Under the “most-susceptibile MCB” MCB approach, MCB levels of 2.5, 5, 7.5, and 12.5\% reduce GMST by approximately 0.5, 1.0, 1.25, and 2.0,$^\circ$C, respectively (Figure~3 in \textit{Chen et al. (2025)}). For the regional deployments, the GMST reduction ranges from 0 to 1,$^\circ$C, as indicated by the color scale in Figure~2.

We first assess whether the global teleconnection network under MCB perturbations remains closer to the baseline climate, shifts toward its pre-industrial configuration, or reorganizes into a distinct state. In the experiments considered here, MCB is applied to offset greenhouse gas-driven warming \citep{Chen2024GL108860,Chen2025JD041245,Haruki2026}, rather than explicitly restore the pre-industrial climate state. Nevertheless, the baseline and pre-industrial states provide useful bounds for evaluating the reorganization of the teleconnection network. We also directly compare the baseline and pre-industrial states to quantify the changes that have already occurred between them under SSP2-4.5 warming.

To address this question, we apply the covariance fingerprinting framework \citep{Vos2025} (Figure~\ref{f:CF_global}; for details see Methods, Table SI~1). This framework treats the climate system as an interconnected network and projects the covariance structure of the 2035--2069 period onto the pre-industrial or the baseline covariance state. It provides a quantitative measure, termed the similarity metric, that quantifies how the structure of climate variability is reorganized relative to a reference state. The similarity metric, $S$, is defined as:

\begin{equation}
  S^{\rm PI}_{\rm MCB} =
  \frac{\left\langle C_{\rm PI},\, C_{\rm MCB} \right\rangle_F}
       {\|C_{\rm PI}\|_F \, \|C_{\rm MCB}\|_F},
\end{equation}
where $C$ denotes the covariance matrix, $\langle \cdot , \cdot \rangle_F$ the Frobenius inner product, and $\|\cdot\|_F$ the Frobenius norm. By construction, $S$ measures the similarity of the full covariance structure across all thermodynamic modes, including the GMST. For example, in Eq.~1, $S$ quantifies the similarity between the covariance structures of $C_{PI}$ and $C_{MCB}$. A value of $S = 1$ indicates identical covariance structures between $C_{PI}$ and $C_{MCB}$, whereas values $0<S<1$ indicate that the covariance structures remain positively aligned but differ in magnitude or spatial structure, reflecting a partial reorganization of the teleconnection network. Values $S<0$ indicate that the covariance structures are negatively aligned, implying a reversal in the sign of teleconnections, where regions that previously covaried positively now covary negatively, and vice versa.

Figure~3 shows the covariance fingerprinting similarity metric $S$ for the two MCB perturbation datasets relative to the pre-industrial and baseline states. The baseline ensemble exhibits a similarity of $0.875\pm$0.02 (ensemble mean $\pm$ one standard deviation) to the pre-industrial covariance structure, several MCB deployments produce covariance patterns that are slightly more similar to the pre-industrial patterns compared to the baseline. This partial shift toward the pre-industrial covariance structure is most evident in the MCB 2.5\% experiment ($S=0.92$), Indian Ocean (IO, $S=0.91$), South Indian (SI, $S=0.915$), and the North Atlantic (NA, $S=0.895$). In these cases, MCB partially shifts the covariance structure toward its pre-industrial configuration, counteracting part of the anthropogenically induced departure from that state. Larger perturbations (MCB  7.5\%, and 12.5\%) and certain regional deployments (SEP, SEA) show reduced covariance similarity to both the pre-industrial and baseline states. These results show that the impact of MCB on the global teleconnection network depends on both the perturbation level and deployment location, which influence whether the network becomes more or less similar to its pre-industrial or baseline configuration. These network-level shifts motivate examining how MCB affects individual modes of internal climate variability.

\section*{MCB alters the variance and periodicity of major modes of climate variability}

We next examine the response of individual modes of internal climate variability to MCB forcing. Figures~4--5 show that across MCB experiments (Table~SI~1), MCB modifies both the temporal variance (the magnitude of fluctuations over time) and the dominant periodicity (the characteristic cycle length) of the leading modes of internal variability. In the “most-susceptibile MCB” MCB approach, the variance of most modes does not scale monotonically with increasing perturbation level (Figure 4). ENSO is a notable exception, exhibiting a systematic reduction in variance with increasing perturbation strength. This behavior is consistent with \textit{Xing et al. (2025)} \citep{Xing2025}, who identified mechanisms for ENSO weakening in their MCB simulations. Specifically, they showed that MCB-induced shortwave cooling of the subtropical and eastern Pacific reduces moist static energy, increases atmospheric stability and subsidence. These changes are characterized by suppressed eastern-Pacific convection, weaker anomalous westerly currents during El Niño development, and altered thermocline structure. Consequently, the zonal-advection, thermocline, and upwelling feedbacks that normally amplify ENSO sea-surface-temperature anomalies are substantially weakened, limiting anomaly growth and reducing ENSO variance.
Dominant periodicities are also found to vary across with perturbation levels (Figure~4), indicating shifts in the characteristic timescales of variability, whereas variance reflects changes in the amplitude of fluctuations. The characteristic cycle lengths of the modes (Figure~4) change substantially under MCB, in some cases extending beyond the spread of the baseline ensemble. For example, the characteristic ENSO cycle length varies from approximately 3 to 6 years across the perturbation levels, compared with a baseline value of $3.1\pm0.7$ years.
The regional deployments (Figure~5) introduce even greater heterogeneity in the responses across deployment locations, damping variability in some modes while amplifying others and altering their dominant periodicity. Thus, the dynamical adjustment depends not only on the forcing magnitude but also critically on the deployment location.

\section*{Reorganization of the major modes of climate variability teleconnection patterns under MCB}
Next we examine how MCB reorganizes the spatial teleconnection patterns associated with the leading modes of internal climate variability. To quantify the change, we first estimate the baseline teleconnection patterns in the absence of MCB using multiple linear regression of local surface temperature onto standardized climate-mode indices and GMST (Figure~SI1; see Methods for details). This regression quantifies the spatial imprint of each mode on surface temperature variability and provides a reference teleconnection pattern against which MCB-induced changes can be evaluated. Regression coefficients quantify the local temperature response per unit change for each climate index. The baseline regression (without MCB forcing) reproduces the canonical teleconnection patterns (Figure~SI~1): ENSO exhibits strong covariability between the Niño~3.4 state and surface temperatures across the tropical Pacific, Australia, Africa, and parts of the extratropics \citep{Alexander2002,Trenberth1998}; NAO and SAM display characteristic annular patterns associated with dipolar pressure anomalies between polar and midlatitude regions \citep{Hurrell1995,Thompson2000,Marshall2003}; and PDO shows its canonical North Pacific structure \citep{Mantua1997}. Nevertheless, the PDO operates on multidecadal timescales, the 35-year analysis period captures only a limited number of PDO fluctuations. Results involving PDO variability should therefore be interpreted cautiously. Regression coefficients for GMST are positive nearly everywhere, with enhanced warming at high latitudes. These baseline patterns, therefore, serve as the reference state for assessing how MCB modifies teleconnection structures.

Figure~6 shows the differences in multiple linear regression coefficients between the ensemble means of the ``most-susceptibile MCB'' MCB~5\% and baseline simulations for GMST, ENSO, NAO, SAM, PDO, and IOD. Gray hatching indicates grid cells in which fewer than 80\% of the 160 pairwise ensemble comparisons agree on the sign of the change. Although the enhanced cloud reflectivity produced by MCB leads to an overall reduction in GMST, localized warming remains over regions including northeastern Africa, Central Asia, and southern South America \citep{Chen2025JD041245,Haruki2026}. The ENSO teleconnection pattern under MCB~5\% also exhibits relative warming over East and central Asia and South America, together with additional warming over the Maritime Continent and southern North America. Changes in the NAO pattern are characterized by relative warming over parts of North and South America and northwestern Africa, whereas the IOD pattern shows warming over the Sahel and Central Asia. "most-susceptibile MCB" MCB perturbation level of only 2.5\% already modifies several established teleconnection patterns (Figure~SI2). Thus, even relatively weak forcing can alter the spatial pathways through which modes of climate variability affect remote regions. These changes extend well beyond the MCB deployment regions and influence modes whose centers of variability are geographically distant from the seeded areas. As the perturbation level increases to 7.5\% and 12.5\% (Figures~SI3--SI4), departures from the baseline teleconnection patterns generally increase in both magnitude and spatial extent. This progressive reorganization suggests that MCB may produce larger adjustments in atmospheric circulation and in the pathways through which the leading modes of variability influence regional climate.

To assess whether these changes exceed the range expected from internal variability, Figure~7 compares the ensemble spread of the baseline and MCB~5\% teleconnection-pattern diagnostics, calculated relative to the baseline ensemble-mean regression maps. The bars show the ensemble-mean pattern correlation and amplitude scaling. Blue bars represent individual baseline members compared with the baseline ensemble mean and therefore characterize the spread associated with internal variability. Orange bars represent MCB~5\% members compared with the same baseline ensemble mean. Error bars indicate the 5th--95th percentile range across ensemble members. The GMST, ENSO, and IOD pattern correlations, as well as the amplitude of the IOD pattern, differ significantly between the baseline and MCB~5\% ensembles.

We extend the analysis of the spatial pattern correlations and amplitude ratios between the climate modes and local monthly mean temperatures to include the MCB~2.5, 5, 7.5, and 12.5\% perturbation levels (Figure~8), as well as the regional deployment experiments (Figure~9). Each teleconnection pattern and amplitude is compared with both the pre-industrial state and the baseline ensemble mean. The analysis reveals pronounced mode-dependent trade-offs in teleconnection reorganization.
For most modes, stronger ``most-susceptibile MCB'' approach perturbations drive teleconnection structures progressively farther from their pre-industrial configuration (Figure~8). PDO and SAM show partial shifts toward their pre-industrial pattern, whereas ENSO  and IOD teleconnections diverge increasingly from the pre-industrial (and the baseline) state as perturbation level increases. Regional MCB deployments exhibit even stronger trade-offs among variability modes (Figure~9). SEP MCB deployment increases similarity to the pre-industrial state for GMST and PDO, but reduces similarity for ENSO and IOD. In contrast, deployment in the NEP enhances similarity for GMST and IOD, while degrading ENSO teleconnections relative to the pre-industrial state. 
We also extended our analysis to include the least-susceptible MCB experiments conducted with CESM2 \citep{Chen2024GL108860}, in which MCB is applied over regions characterized by relatively low cloud susceptibility to aerosol perturbations. These experiments consider four deployment scenarios, covering 10, 20, 30, and 40\% of the ocean area. We compared them with the most-susceptibile MCB experiments using identical regression and spatial-comparison procedures over 2035–2069 (Figures SI 5–6). This comparison uses 2-m air temperature rather than the surface temperature variable used in the main analysis and is restricted to four temperature-derived indices (GMST, ENSO, PDO, and IOD), as the pressure fields required to calculate NAO and SAM were unavailable. Relative to the 16-member SSP2-4.5 baseline ensemble-mean and the pre-industrial coefficient maps, the least-susceptible experiments retain high pattern correlations for ENSO and moderate correlations for IOD, comparable to those found in the weaker most-susceptibile experiments (2.5\% and 5\%). In contrast, higher deployment levels under the most-susceptibile strategy (7.5\% and 12.5\%) generally produce larger departures from the reference teleconnection patterns. These results indicate that MCB-induced changes in teleconnection patterns are sensitive to both the geographic location and strength of deployment, with responses differing across climate modes. Thus, the responses vary across deployment strategies and levels. 

These results indicate that no single deployment strategy increases similarity to the pre-industrial teleconnection patterns across all modes of variability. Improvements in similarity for some modes can coincide with reduced similarity in others, suggesting trade-offs in the response of the global teleconnection network to MCB. Thus, MCB strategies designed to reduce global warming can produce contrasting responses across different modes of climate variability.

\section*{Discussion and Conclusions}

SRM is typically evaluated by its ability to offset greenhouse gas-driven warming. However, climate risk is mediated not only by changes in the global mean temperature but also by weather patterns that are influenced by the structure, amplitude, and periodicity of internal variability modes. Here, we show that MCB reorganizes the spatial patterns of internal climate modes as well as the global teleconnection network. 
Across perturbation levels and deployment locations, MCB is shown to modify the variance and dominant periodicity of major modes of variability in a non-monotonic and mode-dependent manner. For example, ENSO exhibits particularly strong sensitivity to MCB perturbations in the Pacific Ocean, with variance decreasing as perturbation level increases \citep{Xing2025}, accompanied by shifts in dominant periodicity (Figures~4-5). Different MCB deployments introduce pronounced geographic dependence, with some locations damping variability in certain modes while amplifying others. The dynamical response, therefore, depends on both the perturbation level and the deployment location.

Beyond altering the amplitude and characteristic timescales of the internal variability modes, MCB also reshapes the atmospheric pathways through which climate anomalies are transmitted between regions via teleconnections. Our covariance-fingerprinting analysis shows that subtle "most-susceptibile MCB" perturbations and some regional deployment strategies can shift the global covariance structure toward its pre-industrial configuration relative to the baseline state (Figure~3). In contrast, stronger perturbations and selected regional deployments produce covariance structures that are less similar to the baseline climate teleconnection network (Figure~3). The shift toward the pre-industrial configuration should not be interpreted as a primary objective of MCB, which is designed to reduce warming rather than restore the climate system to its pre-industrial state. Nevertheless, this shift provides an additional perspective on the extent to which MCB reverses anthropogenically driven changes in large-scale climate variability and teleconnection patterns. 
Multi-linear regression further demonstrates that teleconnection structures diverge in ways not captured by variance metrics or global-mean temperature alone and expose pronounced trade-offs across modes (Figures~6-9 \& SI~2-6). 

Interestingly, the least-susceptible MCB experiments produce changes in teleconnection patterns comparable to those observed under the weaker most-susceptibile deployments (2.5\% and 5\%; Figures~SI~5 and 6). However, increasing the deployment area from 20\% to 40\% in the least-susceptible strategy appears to have a smaller additional impact on teleconnection patterns than increasing the perturbation level from 5\% to 12.5\% under the most-susceptibile strategy. This suggests that the sensitivity of large-scale teleconnections to MCB depends not only on the extent or strength of deployment but also on the geographic location of MCB deployment. 

Deployments that improve similarity to pre-industrial teleconnection structure for some modes degrade similarity for others, and no single deployment strategy consistently increases similarity to the pre-industrial configuration across all modes. The induced changes extend well beyond regions of direct cloud perturbation and affect modes whose core dynamics lie far from the deployment areas (Figures~6-9 \& SI~2-6), likely through modifications of large-scale atmospheric bridges and stationary wave responses \citep{Hoskins1981,Alexander2002,Trenberth1998,Kravitz2013,Rasch2024GMD_MCBprotocol}. These results suggest that MCB reshape the dynamical connectivity of the climate system rather than simply reversing anthropogenic warming patterns.

Evaluating MCB solely through global or regional temperature responses therefore obscures consequential reorganizations of the climate teleconnection network. Because droughts, floods, and heatwaves are strongly governed by teleconnections \citep{Trenberth2015,yeh2018enso,Mukherjee2021,Abiy2019,Dilley1995}, such structural shifts in teleconnections may alter the spatial coherence, persistence, and compound nature of climate extremes. These findings caution against interpreting MCB impacts based on mean-temperature framework alone \citep{Deser2012,Trenberth2015,Kravitz2016,Tilmes2018}. Robust evaluation of climate interventions therefore requires diagnostics that explicitly capture changes in teleconnection connectivity and internal variability.

The analysis presented here is based on simulations from a single Earth system model, CESM2 \citep{Danabasoglu2020CESM2}. Therefore, the quantitative magnitude and regional expression of the responses should not be interpreted as universal across models. Nevertheless, this study demonstrates conceptually that MCB can alter the intensity, periodicity, and teleconnections of major modes of climate variability. These dynamical responses should therefore be considered when evaluating potential deployment strategies. We expect their magnitudes to vary across models due to nonlinear feedbacks and differences in model parameterizations, particularly those related to aerosol--cloud interactions. However, the multi-model comparison by \textit{Hirasawa et al. (2026)} suggests that the broad climate responses to MCB are generally consistent across models for GMST and global precipitation, although the aerosol amounts required to achieve a given cooling differ. 

In addition, ensembles are available only for the baseline and MCB 5\% experiments. For the other MCB perturbation levels and deployment configurations, only a single simulation is available; therefore, we cannot robustly separate the forced response from internal variability \citep{Deser2020LE,maher2021large}. In these cases, we assess only whether the simulated response falls within or outside the ranges sampled by the baseline and preindustrial ensembles, rather than assigning formal statistical significance to the differences. Although the magnitude and regional expression of climate responses may differ across models and forcing implementations, CESM2 includes state-of-the-art representations of cloud microphysics and aerosol--radiation interactions \citep{Gettelman2019,Neale2010CAM5}, which are central to MCB experiments \citep{Latham2008,Rasch2009}. Recent coordinated experiments and protocol studies indicate that different representations of MCB forcing, including explicit sea-salt aerosol injection and prescribed cloud droplet number concentration perturbations, can produce comparable global-mean radiative forcing and broadly similar large-scale circulation responses, despite differences in regional cloud and precipitation patterns \citep{Rasch2024GMD_MCBprotocol}. Because our analysis focuses on the covariance structure of climate variability and teleconnections rather than absolute climate responses, our results provide insight into changes in the large-scale dynamical structure of climate variability. This interpretation is most strongly supported for the MCB 5\% experiment, for which multiple ensemble members are available, and should be regarded as indicative for the single-member experiments. In particular, teleconnection pathways linking major modes of variability (e.g., ENSO, NAO, and SAM) are governed by large-scale atmospheric dynamics, highlighting how regional MCB forcing can influence the broader climate system through large-scale dynamical pathways. Nevertheless, the magnitude and spatial patterns of these responses may depend on the background climate state and the representation of aerosol–cloud processes. Coordinated multi-model and multi-member experiments \citep{Kravitz2015,Tilmes2018,hirasawa2026g6} will be important for assessing the extent to which these teleconnection responses represent a general property of the climate system, and future assessments of climate intervention strategies should complement traditional metrics of mean climate response with network-based diagnostics of teleconnections \citep{Rasch2024GMD_MCBprotocol,Vos2025}.

\section*{Methods}
All analyses are performed using monthly mean surface temperature anomalies and surface pressure fields.
This study uses the covariance-based teleconnection framework \citep{Vos2025} and multi-linear regression \citep{Vos2025} to diagnose changes in global and regional teleconnection structure and assess the climatic impacts of MCB. We evaluate MCB-induced changes relative to both the pre-industrial and baseline (SSP2-4.5 without MCB) states, thereby separating MCB effects from background anthropogenic forcing.

\subsection{Covariance fingerprinting}
The vectors $\mathbf{z}_i$ of monthly surface temperature anomaly in all of the grid points are arranged in the matrix Z as follows:
\begin{align*}
  Z=(\mathbf{z}_1,\cdots,\mathbf{z}_N),
\end{align*}
then the covariance matrix C is given by:
\begin{align*}
  C = ZZ^T/(N-1).
\end{align*}
We define a fingerprinting measure, $S$, that quantifies the similarity of the MCB, the baseline and the pre-industrial control run simulations in covariance space,
\begin{align}
  S^{\rm PI}_{\rm X} = \frac{\left\langle  C_{\rm PI}, C_{\rm X}\right\rangle_F}{\|C_{\rm PI}\|_F \cdot \| C_{\rm X}\|_F}.
\end{align}
where we have used Frobenius inner product: $\langle A, B \rangle = \sum_{ij} A_{ij} B_{ij} = \mathrm{tr}(A^T B)$, and the Frobenius norm: $\|A\|^2_F = \sum_{ij} A_{ij}^2$. C denotes the covariance matrix, and the subscript denotes the simulation description. The index $X$ denotes the applied MCB perturbation level in the "most-susceptibile MCB" experiments, with $X = 0, 2.5\%, 5\%, 7.5\%, 12.5\%$ representing the fraction of ocean grid cells subjected to the CDNC perturbation. Similarly, X in the regional deployment datasets corresponds to the sea-salt aerosol emission deployment locations defined in Table~SI~1.

Likewise, we tested the similarity between the MCB model runs and the baseline climate, given by:

\begin{align}
  S^{\rm Base}_{\rm X} = \frac{\left\langle  C_{\rm Base}, C_{\rm X}\right\rangle_F}{\|C_{\rm Base}\|_F \cdot \| C_{\rm X}\|_F}.
  \label{eq:S_obs_alt}
\end{align}

\subsection{Climate indices}

We compute the GMST and the ENSO, NAO, SAM, PDO, and IOD indices from CESM2 surface temperature and surface pressure fields following standard definitions in the literature.

The NAO index is calculated as the difference between surface pressure anomalies at two stations representative of the Azores and Iceland \citep{Hurrell1995,Jones1997}. The SAM index is computed analogously using the zonal-mean surface pressure difference between 40$^\circ$S and 65$^\circ$S   \citep{Marshall2003}.

GMST, ENSO, PDO, and IOD indices are derived from monthly mean surface temperature fields after removal of the local seasonal cycle. GMST is defined as the cosine-latitude-weighted global mean of surface temperature anomalies \citep{Hansen2010}. ENSO variability is quantified using the Ni\~no-3.4 index, defined as the area-mean surface temperature anomaly over the central equatorial Pacific (5$^\circ$S--5$^\circ$N, 170$^\circ$W--120$^\circ$W) \citep{Trenberth1997}.

The PDO is computed following the original definition \citep{Mantua1997}, surface temperature anomalies over the North Pacific (20$^\circ$N--70$^\circ$N) are first corrected by removing the contemporaneous global mean anomaly to isolate regional variability. The leading empirical orthogonal function of the resulting anomaly field is then calculated, and its associated principal component time series is taken as the PDO index. The IOD index is defined as the difference between surface temperature anomalies averaged over the western equatorial Indian Ocean (50$^\circ$E--70$^\circ$E, 10$^\circ$S--10$^\circ$N) and the southeastern equatorial Indian Ocean (90$^\circ$E--110$^\circ$E, 10$^\circ$S--0$^\circ$) \citep{Saji1999}.

\subsection{Index variance and periodicity}

To diagnose changes in the internal climate variability modes, we analyze the variance and dominant periodicity of each climate index for each MCB simulation. Dominant periodicity is assessed using spectral analysis of the index time series. Changes in peak spectral power and bandwidth are used to identify shifts in characteristic timescales associated with ENSO, PDO, NAO, SAM, and IOD under different MCB perturbation levels and locations \citep{Thomson1982,Percival1993,Mann1996}.

\subsection{Multi-linear regression}

We quantify the contribution of internal climate modes to surface temperature variability using multi-linear regression. Local monthly surface temperature anomalies are regressed onto GMST and the modes indices of ENSO, NAO, SAM, PDO, and IOD. Regression coefficients are computed separately for each MCB, the baseline, and the preindustrial simulations. The indices are standardized prior to regression, and orthogonalized using the Gram--Schmidt procedure to reduce collinearity and facilitate interpretation. Orthogonalization is performed sequentially, beginning with GMST and ENSO, then NAO, SAM, PDO, and IOD, similar to previous work \citep{Vos2025}

\subsection{Comparison across MCB perturbations and deployment locations}

For each MCB experiment, regression patterns are compared against both the baseline and preindustrial patterns using spatial correlation and amplitude ratios. This analysis is performed for each regression coefficient index (e.g., ENSO).
Two complementary diagnostics are used to quantify differences between regression patterns: spatial correlation and amplitude ratios. Spatial correlation measures the similarity of the spatial structure between two regression maps, independent of their overall magnitude. It therefore isolates changes in pattern geometry, highlighting whether teleconnections shift in location, change sign, or reorganize spatially. In contrast, the amplitude ratio quantifies the relative strength of the regression coefficients by comparing their spatial norms (or absolute magnitudes), thereby capturing amplification or damping of the teleconnection signal. Together, these metrics distinguish between structural reorganization of teleconnection patterns and uniform scaling effects, allowing us to assess whether MCB primarily alters the spatial configuration of climate linkages, their intensity, or both.

\subsection{Implementation of marine cloud brightening experiments in CESM2}

Two different implementations of MCB are analyzed in this study. The first follows the most-susceptibile framework  \citep{Chen2025JD041245}, in which CDNC is prescribed over selected ocean grid cells to represent enhanced cloud reflectivity. The second follows the regional MCB experiments  \citep{Haruki2026}, in which MCB is implemented by increasing sea-salt aerosol emissions over specific ocean basins.

All simulations analyzed in this study are conducted using CESM2. The baseline (Base) and MCB experiments are conducted under the SSP2–4.5 forcing scenario, and the analysis covers the 35-year period 2035–2069. The Base experiment, without MCB perturbations, comprises 16 ensemble members. The most-susceptible MCB experiments comprise four perturbation levels (2.5\%, 5\%, 7.5\%, and 12.5\%), with 10 ensemble members for MCB 5\% and a single realization for each of the remaining perturbation levels \citep{Chen2025JD041245}. The regional MCB experiments comprise 13 geographically distinct deployment configurations, each represented by a single realization: Indian Ocean (IO), South Western Pacific (SWP), South Indian Ocean (SI), South Atlantic (SA), North West Pacific (NWP), North West Atlantic (NWA), North Indian Ocean (NI), North Atlantic (NA), North East Pacific (NEP), South East Pacific (SEP), South East Atlantic (SEA), North Pacific (NP), and South Pacific (SP) \citep{Haruki2026} (See Table~SI~1). We additionally analyze four least-susceptible MCB experiments, covering 10\%, 20\%, 30\%, and 40\% of the ocean area, each represented by a single realization \citep{Chen2024GL108860}. A pre-industrial control simulation serves as a reference for evaluating changes in internal climate variability and teleconnection structure. Further details of the experimental design, model configuration, deployment strategies, and implementation of the MCB perturbations are provided in the aforementioned studies.

In the "most-susceptibile MCB" experiments  \citep{Chen2025JD041245}, MCB is implemented in CESM2 by prescribing CDNC values in the CAM6 atmosphere model \citep{Mulmenstadt2020}. CDNC is set to 375~cm$^{-3}$ for low-level liquid clouds over selected ocean grid cells, while aerosol emissions, aerosol mass, atmospheric chemistry, and sea-salt fluxes remain unchanged. This approach represents an idealized perturbation to cloud microphysics designed to isolate the radiative impact of enhanced cloud droplet concentrations. In these simulations, CDNC perturbations are applied within four marine stratocumulus regions: the Southeast Pacific, Southeast Atlantic, Northeast Pacific, and Northeast Atlantic. These regions correspond to the climatological subtropical stratocumulus decks identified over eastern ocean basins, which are considered favorable targets for MCB due to their sensitivity to aerosol perturbations \citep{KleinHartmann1993,Wood2012,Boucher2013,Bellouin2020,Zelinka2020,Myers2021,Chen2025JD041245,Chen2024GL108860}. The perturbation strength is defined by the fraction of ocean grid cells subjected to the CDNC perturbation. Ocean grid cells are ranked by the sensitivity of their shortwave cloud radiative effect to increases in CDNC, and progressively larger fractions of the most susceptible grid cells are included. The perturbation levels analyzed correspond to 2.5\%, 5\%, 7.5\%, and 12.5\% of ocean grid cells receiving the CDNC perturbation (Figure~1).

In addition to the "most-susceptibile MCB" approach, we analyze a suite of regional MCB simulations  \citep{Haruki2026}. In these experiments, MCB is implemented by increasing sea-salt aerosol emissions by 2.5$Tg~yr^{-1}$ within geographically confined marine regions rather than prescribing CDNC directly.

Because the aerosol perturbations are applied locally and cloud susceptibility varies substantially across regions, the resulting radiative forcing differs among deployment locations (Figure~2). This experimental design enables isolation of the sensitivity of cloud--radiation interactions and teleconnection responses to the geographic location of MCB deployment.

By comparing teleconnection responses across the most-susceptibile CDNC experiments and the regional sea-salt aerosol emission experiments, we assess how both the magnitude and geographic location of cloud brightening influence large-scale atmospheric connectivity and internal climate variability.

\clearpage
\section*{Acknowledgments}
The authors would also like to thank Haruki Hirasawa for generously sharing the data from his simulations.
EV would like to thank Eli Tziperman and Peter Huybers for the helpful discussions.
The authors would also like to thank Chih-Chieh Chen for providing the seeding masks for the MCB simulations.
The authors would like to thank three anonymous reviewers for their helpful review and comments.

\section*{Funding}
E.V. and T.G. were supported by the Council for Higher Education of Israel through the project ``Integrating Climate Dynamics, Clouds, and Extreme Events through Teleconnections in Climate Networks.''

\section*{Code Availability}
The analysis scripts used to process the CESM2 output and perform the statistical analyses in this study are available from the corresponding author upon reasonable request.

\section*{Data availability}

The results analyzed here use post-processed data of CESM2, pre-industrial run, SSP2-45 baseline runs, and "most-susceptibile MCB" MCB runs and are available at
\\
https://www.earthsystemgrid.org/dataset/ucar.cgd.cesm2le.output.htm

In addition, we analyzed the post-processed data from the regional MCB perturbation experiments. This dataset is available via Amazon S3 and can be distributed upon request from Haruki Hirasawa.

\section*{Competing interests}
The authors declare no competing interests.

\section*{Author Contributions}
E.V. designed the research, participated in the analysis and the writing, and performed the calculations.
T.G. participated in the discussion of the results and in the writing.

\newpage
\bibliographystyle{naturemag}

\bibliography{Earth}

\clearpage
\newpage
\begin{figure}
[tb!]\centering
\includegraphics[width=1\textwidth]{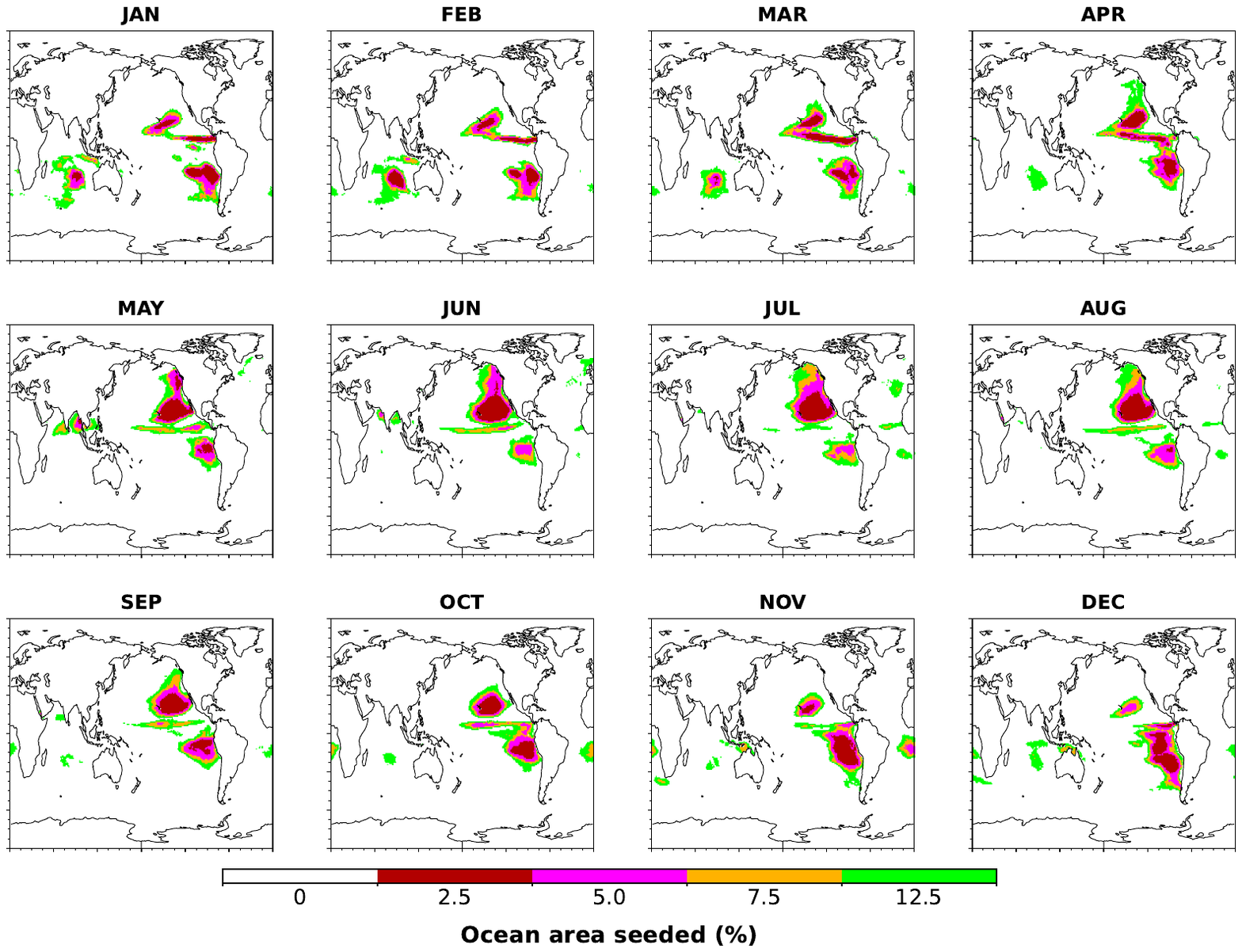}
\caption{
Monthly MCB seeding masks derived from the CESM2 "most-susceptibile MCB" strategy based on \textit{Chen et al. 2025}\citep{Chen2025JD041245}, Colors indicate the minimum ocean-area seeding fraction at which each grid cell is selected, shown here for 2.5, 5.0, 7.5, and 12.5\% of the global ocean area.
}
\label{f:global_percent}
\end{figure}
\begin{figure}
[tb!]\centering
\includegraphics[width=1\textwidth]{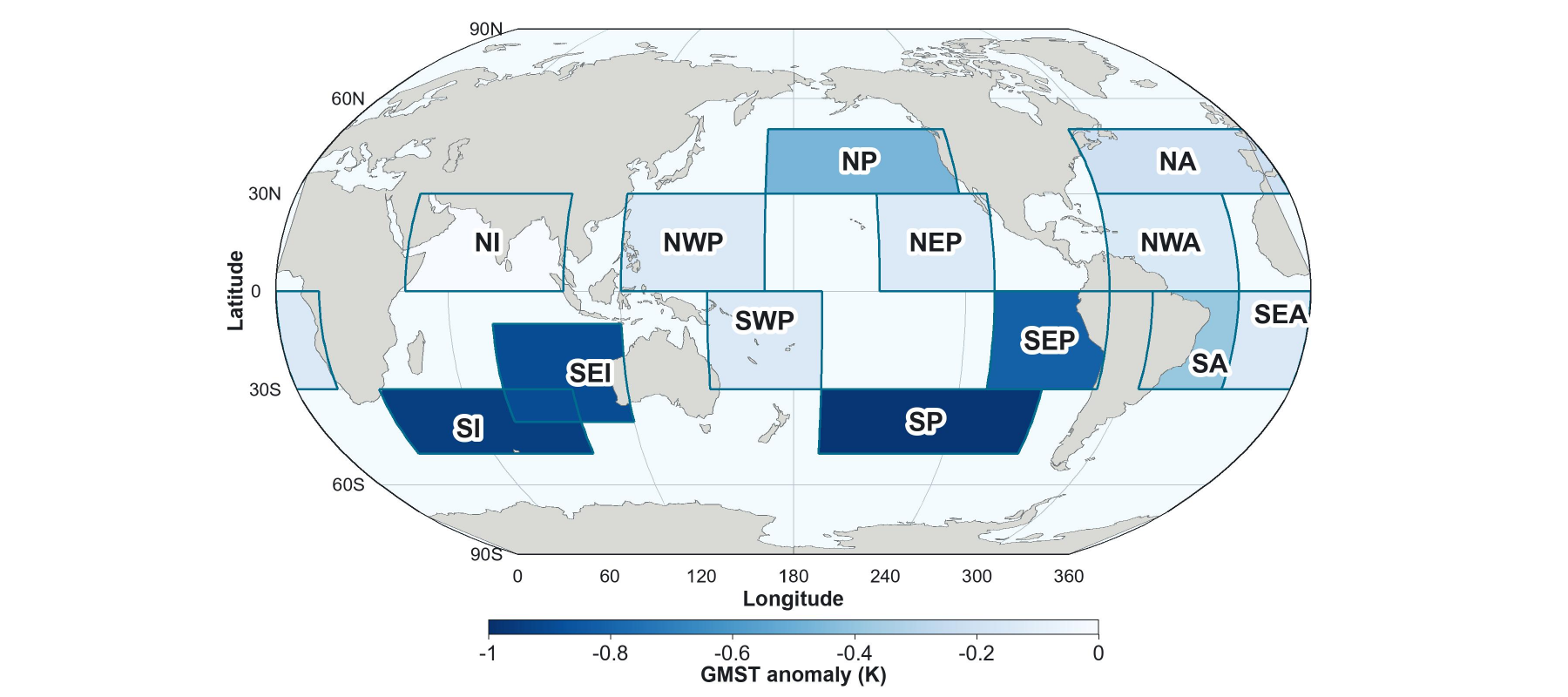}
\caption{
Regional MCB patch domains used in the simulations based on \textit{Hirasawa et al. (2026)}\citep{Haruki2026}. Boxes indicate the named patch regions from the experiment summary (See Table~SI~1). Colors show the global mean surface temperature anomaly associated with each regional patch.
}
\label{f:patch_reg}
\end{figure}
\begin{figure}
[tb!]\centering
\includegraphics[width=1\textwidth]{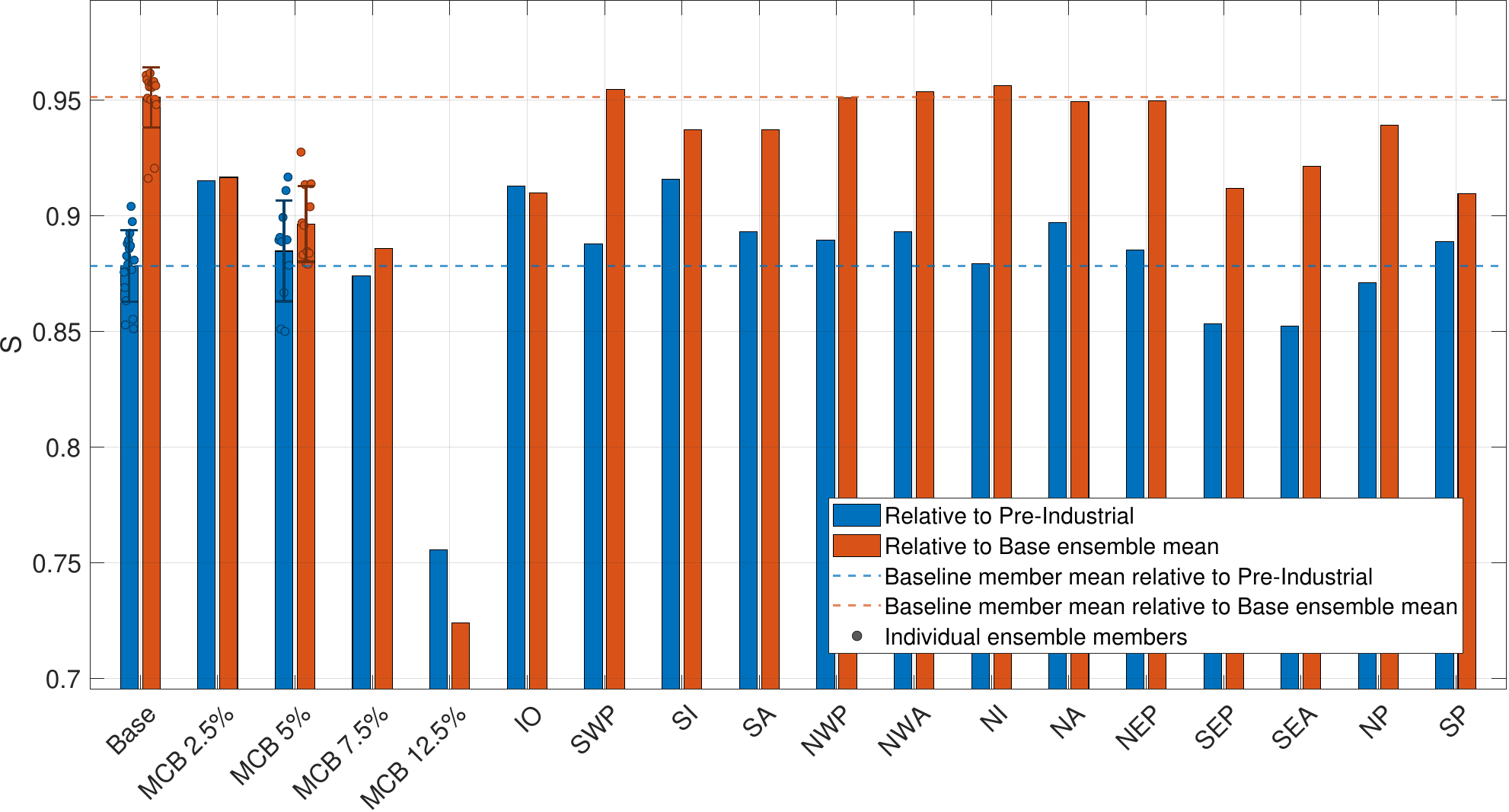}
\caption{
Global covariance fingerprinting of teleconnection changes for MCB experiments.
Bars show the similarity metric $S$ between the covariance structure in the MCB simulations and the pre-industrial (blue) and baseline (without MCB, red) states for different MCB perturbation levels and deployment locations (For details on the deployment locations see Figures 1-2 and Table~SI~1). For the ensemble experiments, bars represent ensemble means, dots indicate individual ensemble members, and error bars represent $\pm$ one standard deviation across ensemble members.
}
\label{f:CF_global}
\end{figure}

\begin{figure}[tb!]
\centering
\includegraphics[width=\textwidth]{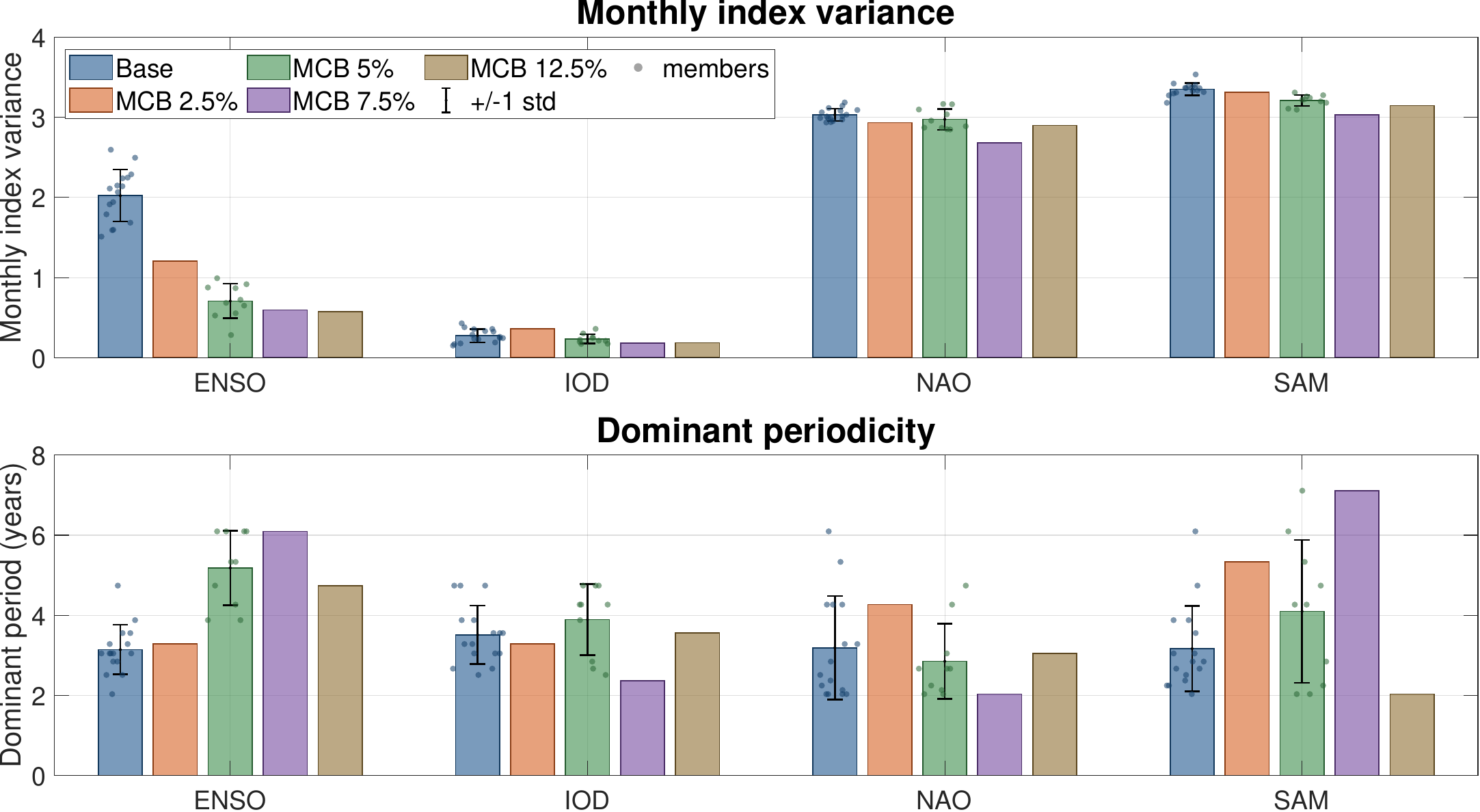}
\caption{
CESM2 climate internal variability modes response across MCB forcing levels for the most-susceptibile MCB approach. The top panel shows the monthly index variance, and the bottom panel shows the dominant periodicity for ENSO, IOD, NAO, and SAM during 2035-2069. For the Base and MCB 5\% experiments, bars represent ensemble means, dots indicate individual ensemble members, and error bars represent $\pm$ one standard deviation across ensemble members. For the remaining MCB experiments, bars represent individual realizations.
}
\end{figure}

\begin{figure}[tb!]
\centering
\includegraphics[width=\textwidth]{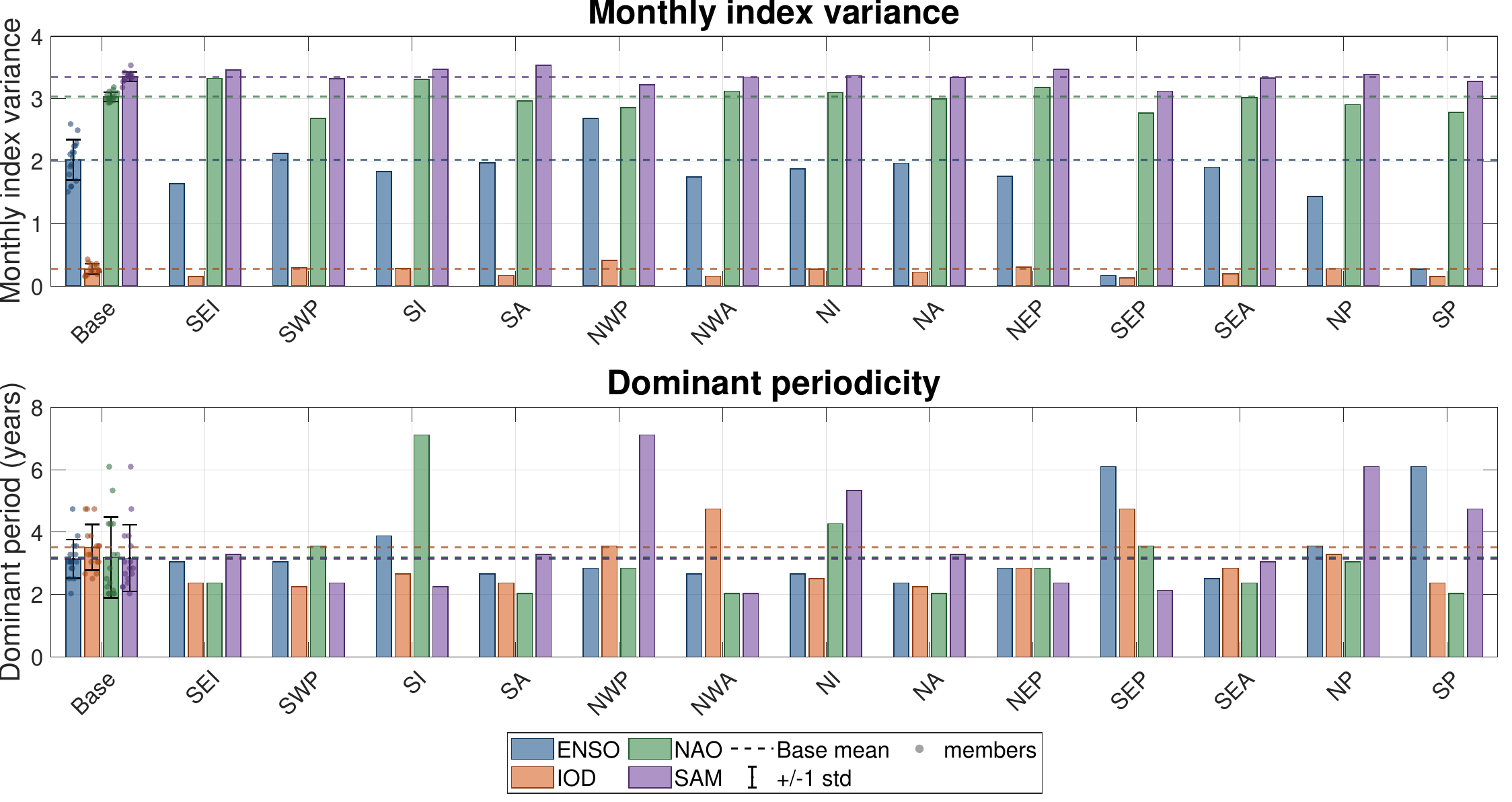}
\caption{
CESM2 climate internal variability modes response for the regional MCB deployments approach. The top panel shows the monthly index variance, and the bottom panel shows the dominant periodicity for ENSO, IOD, NAO, and SAM during 2035-2069. Dots, dashed lines, and error bars show the spread of the ensemble members, the ensemble mean, and one standard deviation, respectively.
}
\end{figure}

\begin{figure}[tb!]\centering
\includegraphics[width=1\textwidth]{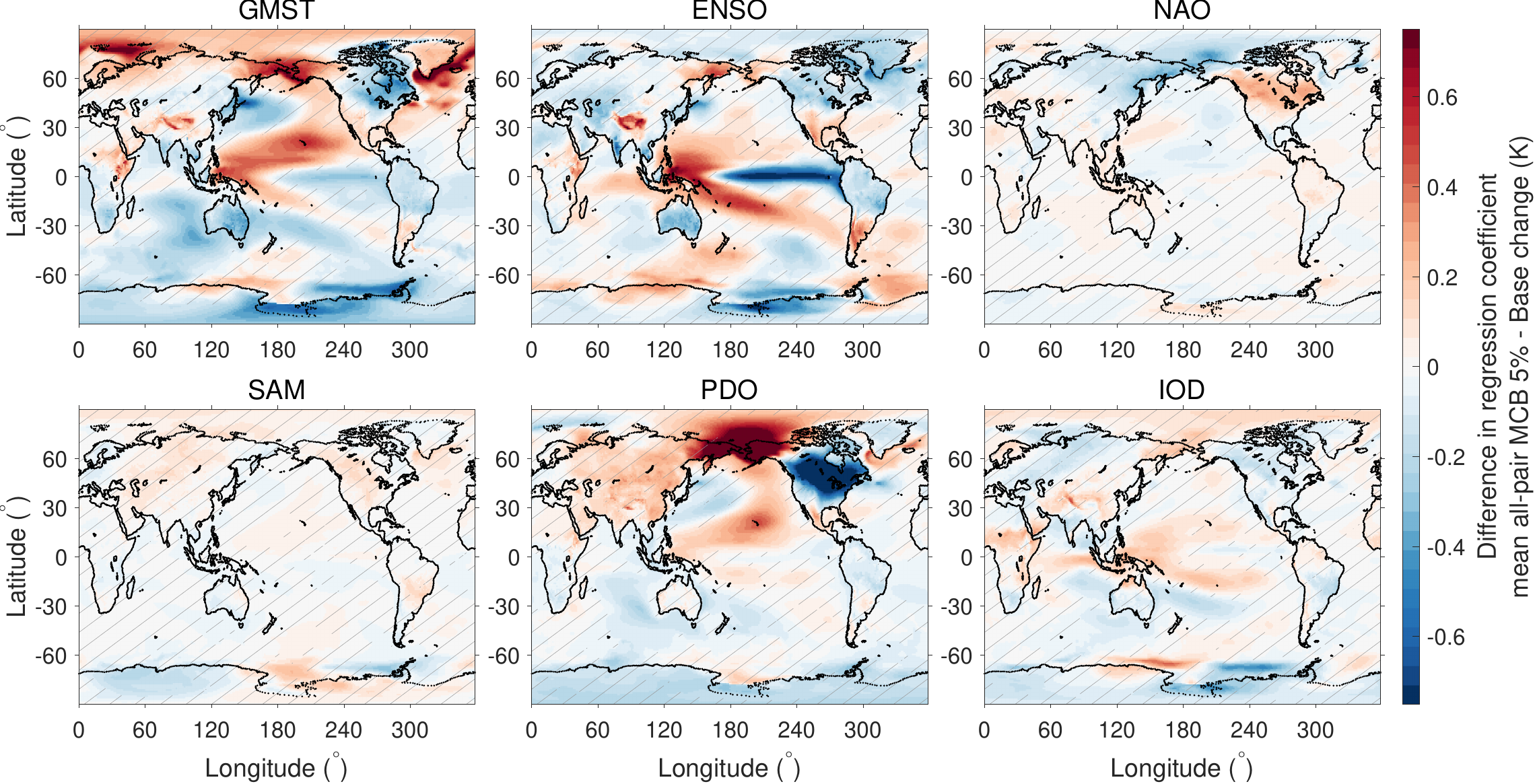}
\caption{
Difference in multiple linear regression coefficients between the MCB 5~\% ensemble and the Base ensemble. Colors show the mean MCB 5\% minus Base coefficient change for GMST, ENSO, NAO, SAM, PDO, and IOD. Gray hatching marks grid cells where fewer than 80\% of the pairwise (160 pairs) changes agree on the sign of the change. Regression coefficients quantify the local temperature response (in K) per unit change for each climate index; changes extend well beyond the MCB perturbation regions.
}
\label{f:MLR_5}
\end{figure}
\begin{figure}[tb!]\centering
\includegraphics[width=1\textwidth]{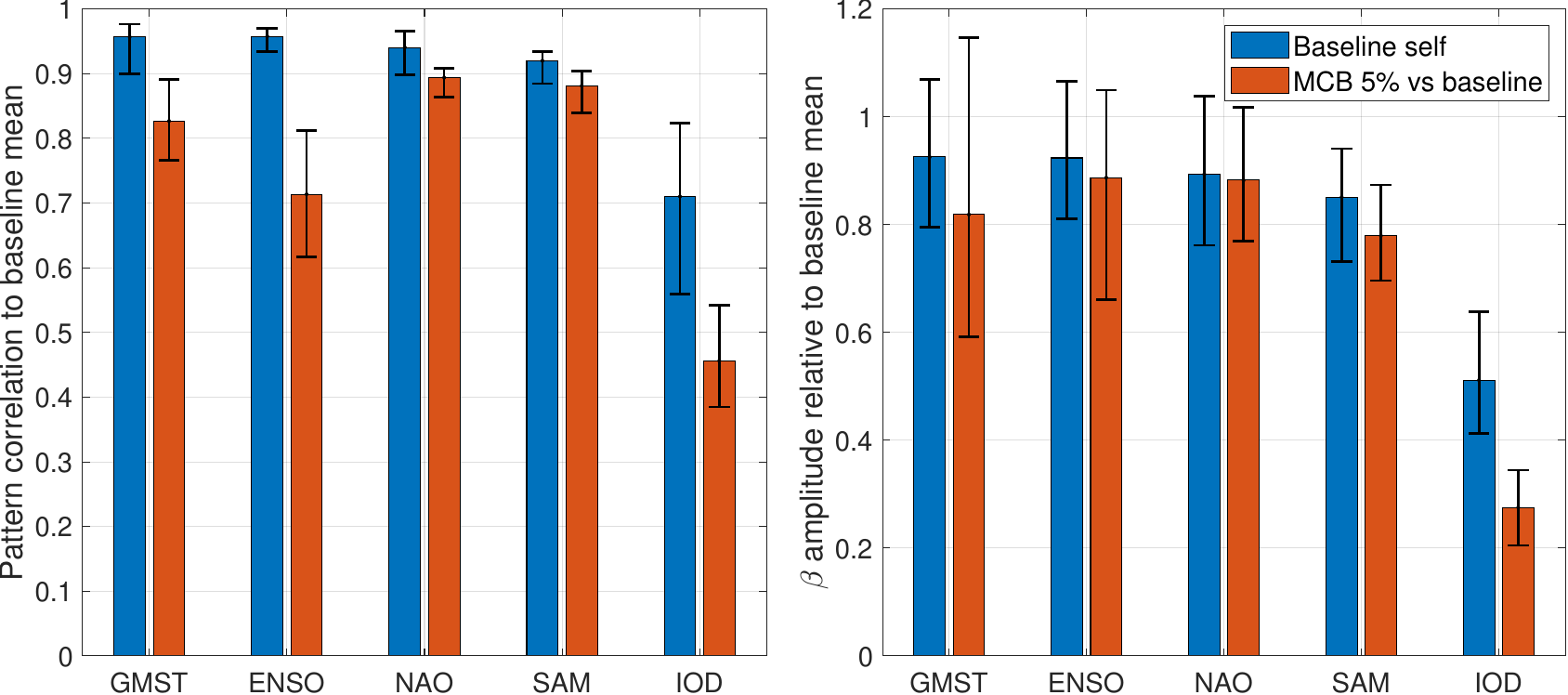}
\caption{
Baseline and MCB 5\% teleconnection-pattern diagnostics relative to the baseline ensemble-mean regression maps. Bars show ensemble-mean pattern correlation (left) and amplitude scaling $\beta$ (right) for GMST, ENSO, NAO, SAM, and IOD. Blue bars show baseline members spread compared with the baseline ensemble mean, and orange bars show MCB 5~\% members spread compared with the baseline ensemble mean. Bars represent ensemble means, and error bars indicate the 5th–95th percentile range across ensemble members. The MCB GMST, ENSO, and IOD patterns and the IOD amplitude are statistically different between the baseline and MCB 5\%.
}
\label{f:MLR_5_bars}
\end{figure}

\begin{figure}[tb!]
\centering
\includegraphics[width=1\textwidth]{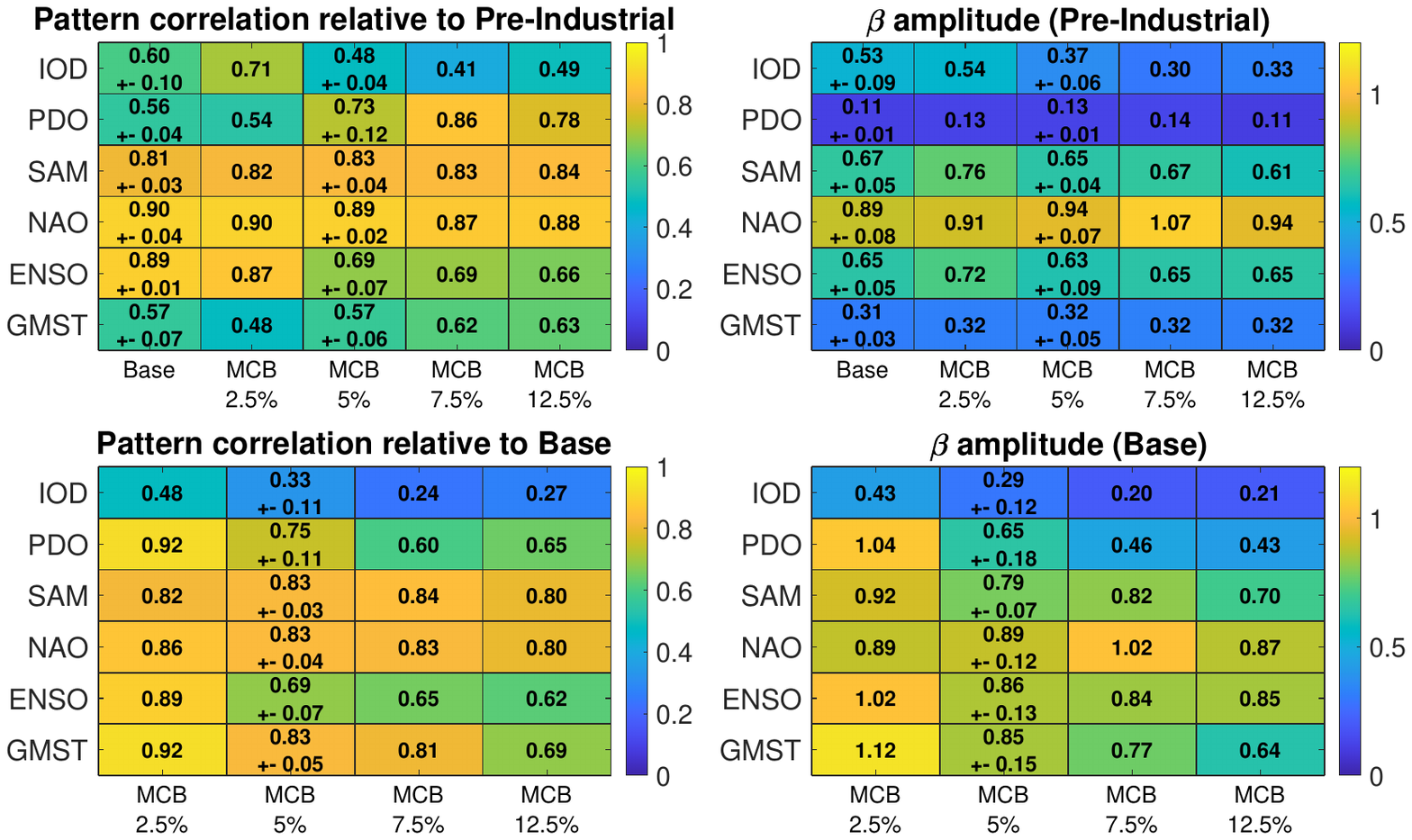}
\caption{Global teleconnection impact of the "most-susceptibile MCB" MCB approach. Heatmaps show pattern correlation and amplitude ($\beta$) of the regression coefficient maps relative to the pre-industrial and baseline references. Rows indicate climate modes, and columns indicate MCB forcing level. Colors show the mean value, cell labels give the signed ensemble mean \(\pm\) 1 standard deviation, where multiple members are available. }
\label{f:tropic_hm}
\end{figure}

\begin{figure}[tb!]
\centering
\includegraphics[width=1\textwidth]{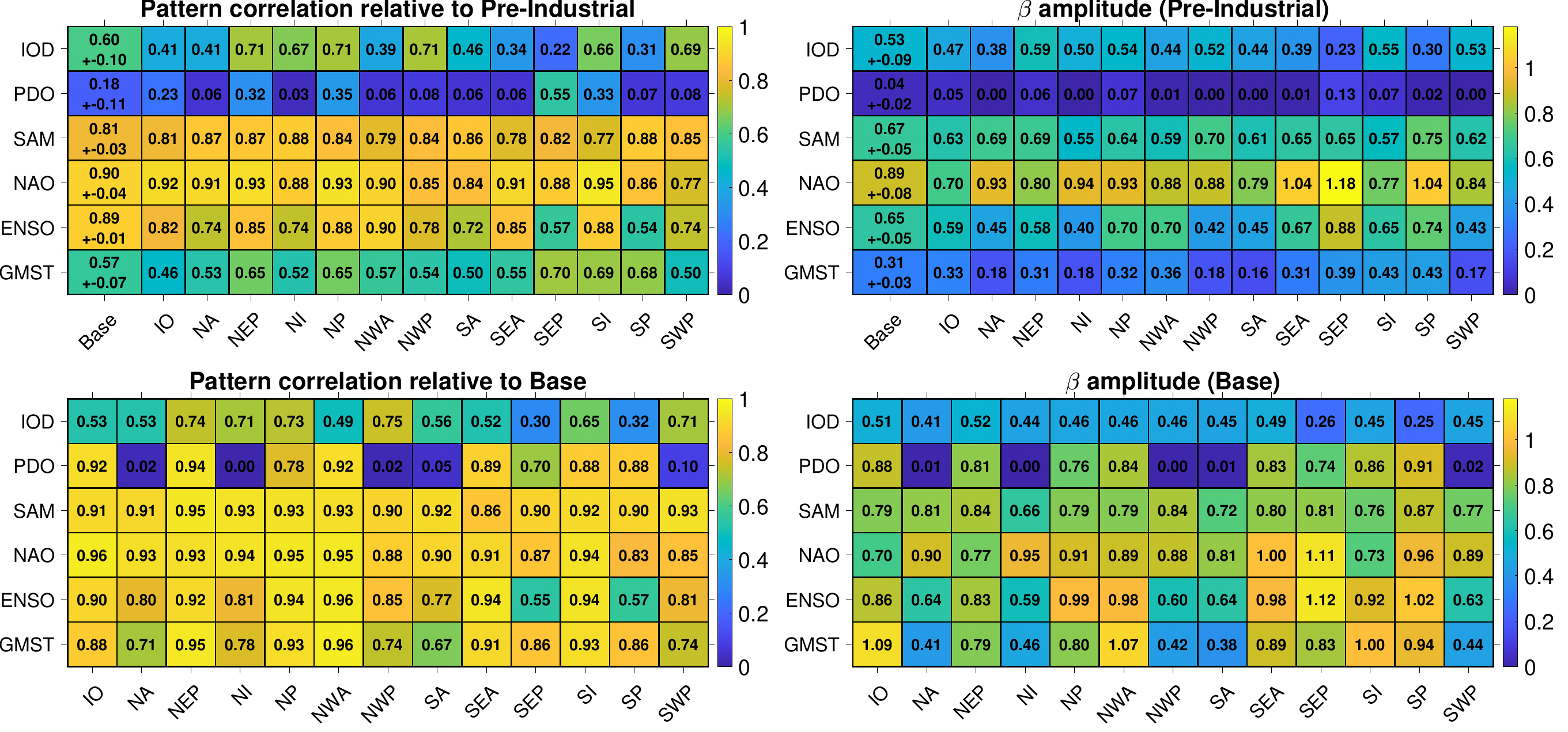}
\caption{
Same as Figure 8 but for regional deployments.
}
\label{f:mid_hm}
\end{figure}

\end{document}